\documentclass[12pt]{article}

\usepackage[a4paper,top=3cm,bottom=3cm,left=3cm,right=3cm,marginparwidth=1.75cm]{geometry}
\usepackage{lineno}
\usepackage[T1]{fontenc}
\usepackage[utf8]{inputenc}

\usepackage[UKenglish]{babel}

\usepackage{ulem}
\usepackage[colorinlistoftodos]{todonotes}
\usepackage{url}
\usepackage{xfrac}
\usepackage{cite}
\usepackage{soul}
\everypar{\looseness=-1}

\usepackage{xcolor}
\usepackage{graphicx} 
\usepackage{subfigure}
\usepackage{longtable}
\usepackage{multirow}
\usepackage{textcomp}
\usepackage{units}
\usepackage{rotating}
\usepackage{amssymb}
\usepackage{amsmath}
\usepackage{array} 
\usepackage[colorlinks=true,linkcolor=blue,citecolor=blue]{hyperref}
\usepackage{caption}
\newcounter{daggerfootnote}

\begin{document}

%\begin{titlepage}

% Header ---------------------------------------------------
\hspace*{\fill} DESY-26-175

% Title --------------------------------------------------
{\bf\boldmath\Large
\begin{center}

Proton Parton Densities from Deep Inelastic Scattering only - from the current to the ultimate picture

\end{center}
}

% Authors 
%-------------------------------------------------
% Please add your name alphabetically
%-------------------------------------------------
\begin{center}
Stephen Maple$^{1}$,
Paul Newman$^{1}$,
Katarzyna Wichmann$^{2}$
\bigskip

{\it\footnotesize
$^1$ School of Physics \& Astronomy, University of Birmingham, B15 2TT, UK \\
$^{2}$ Deutsches Elektronen-Synchrotron DESY, Germany \\ 
}
\end{center}

% Abstract -----------------------------------------------
\begin{abstract}

The HERAPDF2.0 parton distribution functions (PDFs) represent the current state of the art in determinations of the longitudinal structure of the proton using data from Deep Inelastic Scattering (DIS) experiments alone. Their precision is at the few percent level at intermediate Bjorken $x$, but deteriorates quickly for $x\rightarrow1$ and below $x\sim10^{-3}$.
In this study we investigate how this picture may evolve in the future, through a DIS-only global PDF analysis with the inclusion of data from multiple proposed future colliders. Starting from previous work in which simulated Electron-Ion Collider (EIC) data were added to the existing HERA data, we additionally study the impact of simulated data from the proposed Large Hadron electron Collider (LHeC), the Future Circular Collider in eh mode (FCC-eh), or both. The LHeC potentially revolutionises the precision at small $x$, with DIS measurements down to $10^{-6}$, and also improves the uncertainties at high $x$ beyond the already large improvement from EIC data. In the longer term, the FCC-eh may enable further progress at low $x$, extending the sensitivity towards $x\simeq10^{-7}$. We also study the precision of the strong coupling $\alpha_s(M_Z^2)$, which may be extracted by leaving it as a free parameter in the fits. Once again, LHeC and/or FCC-eh data provide an opportunity to significantly improve the precision, even beyond the currently world-leading potential of an EIC determination.
\end{abstract}

% \end{titlepage}

\section{Introduction}
\label{intro}

The Hadron-Electron Ring
Accelerator (HERA) was the first and, to date, the only high energy electron-proton collider. 
Based only on inclusive Deep Inelastic Scattering (DIS) cross section measurements, spanning six orders of magnitude in Bjorken $x$ and squared negative four-momentum-transfer, $Q^2$,
the final HERA DIS data~\cite{H1:2015ubc} remain the core of our knowledge
of proton parton densities (PDFs). 
The HERAPDF2.0 PDFs~\cite{H1:2015ubc} represent the current state of the art in determining proton structure using data from DIS experiments alone. Their precision is at the few
 percent level at intermediate Bjorken $x$, but deteriorates fast
 for $x\rightarrow1$ and also below $x \sim10^{-3}$.
Here we investigate how this
picture may evolve in the future when using only inclusive DIS ingredients 
in proton PDF fits. 
A wider approach, including additionally other collider and fixed-target data in the estimation of PDFs, 
is employed by global PDF fitting groups such as ABMP~\cite{Alekhin:2018pai}, CT~\cite{Yan:2022pzl}, MSHT~\cite{Bailey:2020ooq} and NNPDF~\cite{NNPDF:2021njg}.

The next future colliding beam facility to include $ep$ scattering will be the Electron-Ion Collider~\cite{Accardi:2012qut} (EIC), 
which is expected to begin science operations at Brookhaven 
National Laboratory in the mid 2030s,
and promises to revolutionise our understanding of the 
internal structure of hadrons. 
Additionally, there are plans further in the future for 
a Large Hadron electron Collider (LHeC)~\cite{AbelleiraFernandez:2012ni,LHeC:2020van}, based on the CERN Large Hadron Collider, to provide $ep$ scattering data.
In the more distant future, the CERN Future Circular Collider may operate in electron-hadron mode (FCC-eh)~\cite{FCC:2018byv,FCC:2018evy,FCC:2018vvp}.

The ultimate precision of proton PDF fits using only inclusive DIS measurements may be achieved through the addition of data from the future EIC~\cite{Accardi:2012qut}, 
LHeC~\cite{AbelleiraFernandez:2012ni,LHeC:2020van} and 
FCC-eh~\cite{FCC:2018byv,FCC:2018evy,FCC:2018vvp} colliders to the existing HERA data~\cite{H1:2015ubc}.
DIS measurements over a wide range in centre-of-mass energies will further constrain the proton structure functions, parton densities, and the strong coupling $\alpha_s$, providing new insight into the structure of matter and perturbative QCD.

In this work, we simulate the impact of the full data sets from future $ep$ colliders on the precision of the
proton PDFs and the strong coupling $\alpha_s$, using simulated EIC, LHeC and FCC-eh inclusive neutral current (NC) and charged current (CC) cross section data, with 
kinematic range, resolutions and uncertainties derived from realistic detector designs~\cite{ATHENA:2022hxb,AbelleiraFernandez:2012ni,LHeC:2020van,FCC:2018byv,FCC:2018evy,FCC:2018vvp}.
Given the distant timeline of the FCC-eh collider, we first concentrate on studies of the HERA, EIC and LHeC data together, and then extend these with the inclusion of FCC-eh samples.
The uncertainties obtained in fits with parton evolution governed by the
Dokshitzer–Gribov–Lipatov–Altarelli–Parisi (DGLAP) equations~\cite{Gribov:1972ri,Gribov:1972rt,Lipatov:1974qm,Dokshitzer:1977sg,Altarelli:1977zs} at next-to-next-to-leading order (NNLO) \cite{Moch:2004pa,Vogt:2004mw,Almasy:2011eq,Mitov:2006ic,Blumlein:2021enk,Ablinger:2024qxg,Ablinger:2025awb}
are compared between baselines given by existing
PDF sets and projections with the additional inclusion of simulated EIC, LHeC, and FCC-eh data. 

\section{Simulated data}
\label{pseudo}
\begin{figure}%[htb!]
\begin{center}
\includegraphics[width=.55\textwidth]{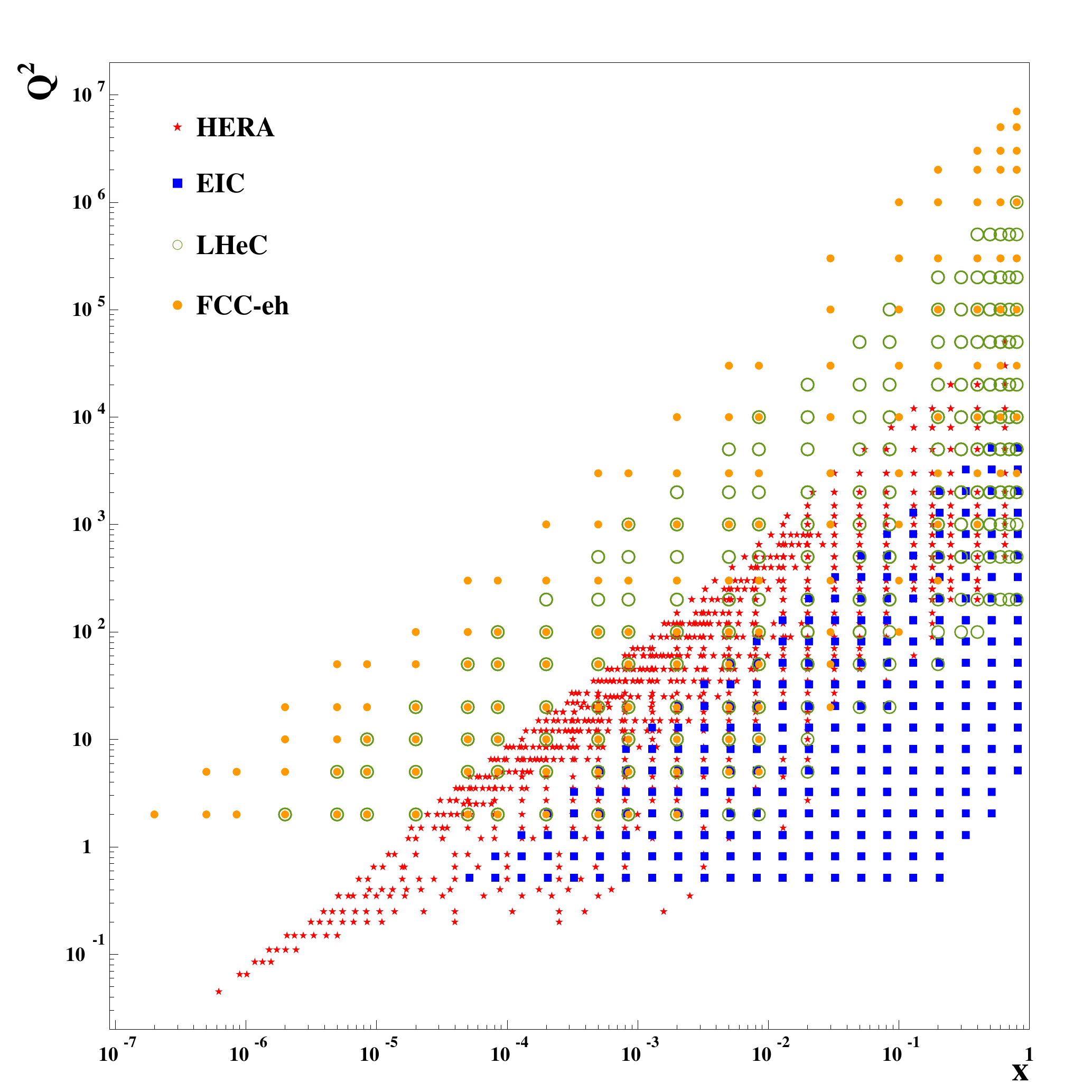}
\caption{Locations in the ($x-Q^2$) plane of the $ep$ neutral current inclusive
DIS data points from HERA (red), EIC (blue), LHeC (green) and FCC-eh (orange).}
\label{phasespace}
\end{center}
\end{figure}

For these studies we use simulated NC and CC DIS measurements (`pseudo-data')
with integrated luminosities corresponding to the total period of 
data taking for each of the three future facilities.
Figure~\ref{phasespace} shows the $x-Q^2$ kinematic plane occupied by the predicted NC measurements from the three colliders. 
The EIC is complementary to the HERA data at large values of Bjorken $x$ and moderate $Q^2$, offering high precision cross section measurements in a region where the uncertainties on the HERA measurements become large, due to limited statistics.
The LHeC and FCC-eh data extend the reach in $Q^2$ of available DIS data by two orders of magnitude, from $Q^2 \sim50000$~GeV$^2$ as achieved by HERA, to $Q^2 \sim10^6$~GeV$^2$ and $Q^2 \sim7\times10^6$~GeV$^2$ respectively.
The LHeC and FCC-eh data will reach 
unprecedented $x$ values in the perturbative regime, down to $10^{-6}$ and $10^{-7}$ respectively. 
This will permit DIS measurements in a much enlarged kinematic region compared to HERA, both in $x$ (low and high) and $Q^2$.
The central values of the pseudo-data are taken from predictions using a fit to  HERA inclusive data
with a parametrisation similar to that of HERAPDF2.0 NNLO~\cite{H1:2015ubc}, but excluding the negative-gluon term from the fit, leaving all other parameters the same.
The negative gluon term is used by the nominal HERAPDF framework to better describe HERA DIS data. However, this term results in negative values for the parton densities at very low $x$ values beyond the HERA range, and therefore cannot be used when producing pseudo-data from the LHeC and FCC-eh.
To have one coherent setup for all studies, the HERAPDF2.0 variant with input $\alpha_s(M_Z^2) = 0.116$ is used, 
for consistency with the HERAPDF2.0Jets NNLO~\cite{H1:2021xxi}
and previous studies of the EIC sensitivity to the strong coupling~\cite{Cerci:2023uhu,Jimenez-Lopez:2026bxi}. 
For all samples, the cross section value for each data point has been randomly smeared according to a Gaussian distribution reflecting the assumed experimental statistical and systematic uncertainties.
The simulated systematic errors, described in detail in Sections~\ref{errors-eic} and~\ref{errors-lhec-fcc}, 
assume rather conservative values
when considering the modern detector technologies and large data sets 
expected at the EIC~\cite{Accardi:2012qut}, LHeC~\cite{AbelleiraFernandez:2012ni,LHeC:2020van} and FCC~\cite{FCC:2018byv,FCC:2018evy,FCC:2018vvp}.
For the purpose of the QCD fits, 
the point-to-point systematic uncertainties are summed in quadrature with the 
statistical uncertainties and the normalisation uncertainties
are treated as nuisance parameters, as in~\cite{H1:2015ubc}.

\subsection{EIC simulated data}
\label{errors-eic}

The detailed experimental apparatus to be deployed at the EIC 
is currently under intense development. The  broad requirements to realise the science programme are well established~\cite{AbdulKhalek:2021gbh}, including the kinematic range and
level of performance expected for inclusive DIS.
For the purpose of this work, the simulated EIC data 
are taken from the studies performed in the
framework of the ATHENA detector proposal~\cite{ATHENA:2022hxb}.
Since the proposal publication, ATHENA concepts have been combined with 
those from the ECCE proposal~\cite{adkins2023design} in the framework
of the new ePIC collaboration.
The results here are not expected to differ significantly for any general purpose EIC
detector. 
 
As shown in Table~\ref{tab:eicsamples}, NC pseudo-data 
for electron-proton scattering are produced with 
integrated luminosities corresponding to 
expectations for one year of  
data collection in each of the five nominal $ep$ beam 
configurations projected for the EIC science programme~\cite{AbdulKhalek:2021gbh},
giving five different centre-of-mass energies, spanning $29<\sqrt{s}<141$~GeV. 
Charged current pseudo-data are also produced, though only at the highest $\sqrt{s}$. 
The pseudo-data assume a binning with five logarithmically-spaced 
$x$ and $Q^2$ values per decade over the 
range\footnote{Here, $y$ is the 
usual inelasticity variable, $y = Q^2/(sx)$.}   
$0.001 < y  < 0.95$,
which is well-justified by the expected resolutions. 
The systematic uncertainties used in this analysis are taken from previous
publications on the prospects of the EIC in measuring the 
PDFs~\cite{Armesto:2023hnw}, the strong coupling~\cite{Cerci:2023uhu} and the longitudinal structure function~\cite{Jimenez-Lopez:2024hpj}.
They follow the considerations in~\cite{AbdulKhalek:2021gbh}, 
which were also adopted in the studies by  
the ATHENA collaboration, and subsequently used in the above EIC studies. 
Most data points have a point-to-point uncorrelated systematic uncertainty of 
1.9\%, increasing to 2.75\% at the lowest 
$y$ values. An additional normalisation 
uncertainty of 3.4\% is ascribed, which is taken to be fully correlated between data at each 
$\sqrt{s}$, 
and fully uncorrelated between data sets with different $\sqrt{s}$.
A more detailed description of the breakdown of these uncertainties can be found 
in~\cite{Jimenez-Lopez:2026bxi}.

\begin{table}[htb!]
\centerline{
\begin{tabular}{|c|c|c|c|}
\hline
$E_p$ (GeV) & $E_e$  (GeV) & $\sqrt{s}$ (GeV) & Luminosity (fb$^{-1}$) \\ \hline 
275 & 18 & 141 & 15.4 \\
275 & 10 & 105 & 100 \\
100 & 10 &  63 & 79.0 \\
100 &  5 &  45 & 61.0 \\
41 &   5 &  29 &  4.4 \\ \hline
\end{tabular}}
\vskip 0.4cm
\caption{Beam energies, centre-of-mass energies and 
integrated luminosities assumed for the 
different EIC configurations considered.
}
\label{tab:eicsamples}
\end{table}

\subsection{LHeC and FCC simulated data}
\label{errors-lhec-fcc}

The LHeC and FCC-eh accelerators are intended to run with both electrons and positrons,
with and without longitudinal polarisation of the lepton beam, for a single
centre-of-mass energy. Additional, shorter runs aimed at producing small samples of data 
with lower $\sqrt{s}$ are also envisioned.
The possible configurations used in these studies for 
the LHeC and FCC-eh measurements
are summarised in 
Tables~\ref{tab:lhecsamples} and~\ref{tab:fccsamples}, respectively,
taken from~\cite{LHeC:2020van} and~\cite{FCC:2018byv}.
Both NC and CC pseudo-data are generated.
The details of the $x-Q^2$ grid, together with the statistical and 
systematic uncertainties for both future colliders, were taken after private communication 
from~\cite{Max}. 
%the web page of Max Klein
This web page contains the $x-Q^2$ grids with the most recent estimations for the statistical and systematic uncertainties. These estimations evolved from the general considerations for the uncertainties that can be found in~\cite{LHeC:2020van} and~\cite{FCC:2018byv}, for the LHeC and FCC-eh, respectively.
For the LHeC, the systematic uncertainties are typically between 0.7\% and 1.5\% for NC and 
around 1.6\% for CC, increasing
for larger $Q^2$ and reaching $\sim$8\% for the highest $Q^2$ bins. 
For the FCC-eh, the systematic uncertainties are between 0.6\% and 2\% for NC and 
around 2\% for CC, increasing
for larger $Q^2$ and also reaching $\sim$8\% in the highest $Q^2$ bins.
The uncertainty assumptions are derived from H1’s achievements with improvements, where justified, by at most a factor of two. 
Two additional
systematic uncertainties, treated as bin-to-bin correlated, were included, accounting for the polarisation and luminosity uncertainties, both  with an assumed value of $1\%$.
\begin{table}[htb!]
\centerline{
\begin{tabular}{|c|c|c|c|c|c|}
\hline
$E_p$ (TeV)& $E_e$ (GeV) & Charge ($e$)  & $\sqrt{s}$ (GeV) & $P_e$ & Luminosity (fb$^{-1}$) \\ \hline
%& & &  &  & lumi (fb$^{-1}$)   \\ \hline 
%7 & --1 & 1296 & --0.8 & 50 \\
7 & 60 & --1 & 1296 & --0.8 & 1000 \\
7& 60 &   --1 &  1296 & +0.8 & 50 \\ 
7& 60 &  +1&  1296 & 0 & 1 \\
1& 60 & --1 &  490 & 0 & 1 \\ \hline
\end{tabular}}
\vskip 0.4cm
\caption{Beam energies, centre-of-mass energies, lepton longitudinal polarisation and 
integrated luminosities assumed for the 
different LHeC configurations considered. 
}
\label{tab:lhecsamples}
\end{table}
\begin{table}[htb!]
\centerline{
\begin{tabular}{|c|c|c|c|c|c|}
\hline
$E_p$ (TeV)& $E_e$ (GeV) & Charge ($e$)  & $\sqrt{s}$ (GeV) & $P_e$ & Luminosity (fb$^{-1}$) \\ \hline
50 & 60 & --1 & 3464 & --0.8 & 1000 \\
50& 60 & --1 &  3464 & +0.8 & 300 \\
50& 60 &  +1&  3464 & 0 & 100 \\
7& 20 &   --1 &  748 & 0 & 100 \\ \hline
\end{tabular}}
\vskip 0.4cm
\caption{Beam energies, centre-of-mass energies, lepton longitudinal polarisation and 
integrated luminosities assumed for the 
different FCC-eh configurations considered. 
}
\label{tab:fccsamples}
\end{table}

\section{EIC and LHeC impact on DIS-only proton PDFs}
\label{herapdf}

We first consider DIS-only fits with the two future colliders that may be realised in the nearer term, the EIC and LHeC.
The results presented in this section are obtained from global QCD fits at NNLO,
performed in the HERAPDF2.0 
framework~\cite{H1:2015ubc} using xFitter, 
an open source QCD fit platform~\cite{Alekhin:2014irh}.
Fits with identical configurations are performed
for HERA data only, corresponding to 
HERAPDF2.0 NNLO~\cite{H1:2015ubc}, and also 
with the additional inclusion of the simulated EIC and LHeC pseudo-data described in Section~\ref{pseudo}. 
To avoid regions that may be strongly affected by higher twist
or resummation effects, a cut on the squared 
hadronic final state invariant mass,
$W^2 = Q^2 (1-x) / x > 10$~GeV$^2$ is included for all data. No such cut was required in the HERAPDF2.0 NNLO fit as the kinematic range is such that $W^2 \gtrsim 270~{\rm GeV^2}$ for all data points. 
The central values of the PDFs with and without the additional pseudo-data
coincide by construction, so the uncertainties can be compared directly.
Below we explore the PDF experimental uncertainties predicted for various fits.

To show the present experimental status of DIS-only PDF fits, we use the HERAPDF2.0 predictions obtained by fitting HERA data only. 
The commencement of science operations at the EIC is currently planned for the 2030s, before the LHeC or FCC-eh. The precision achieved by a fit to HERA + EIC data was previously evaluated in \cite{Armesto:2023hnw}, which serves as a baseline 
for the next step.
On top of this baseline fit we add the LHeC pseudo-data
and compare the precision achieved for various parton distributions.
\begin{figure}[htbp!]
\begin{center}
\includegraphics[width=.29\textwidth]{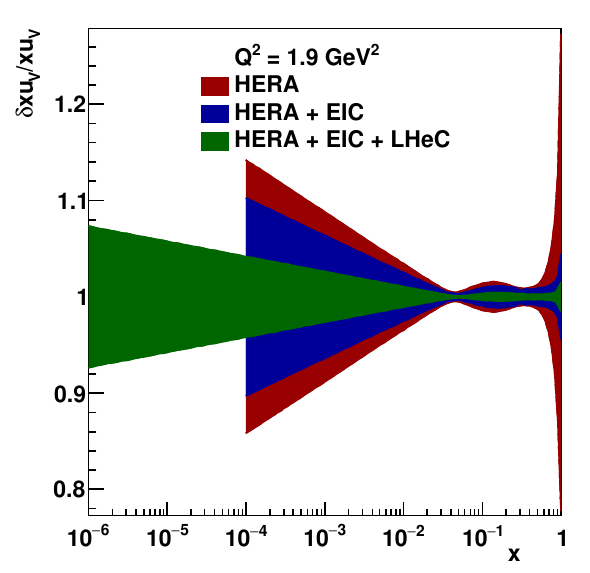}\hspace{0.4cm}
\includegraphics[width=.29\textwidth]{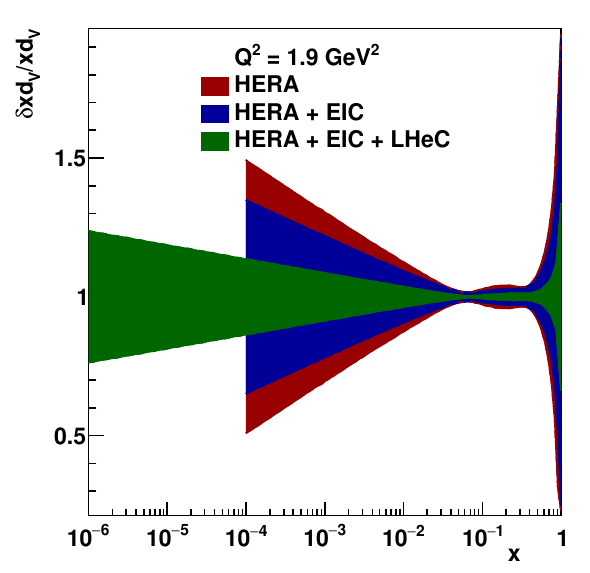}\\
\includegraphics[width=.29\textwidth]{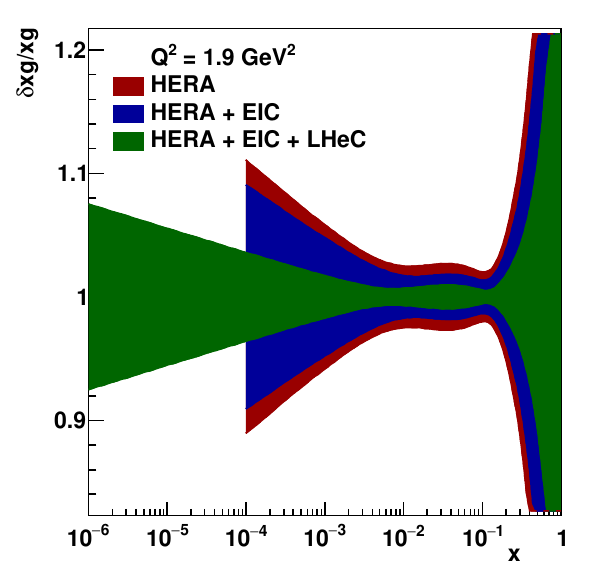}\hspace{0.4cm}
\includegraphics[width=.29\textwidth]{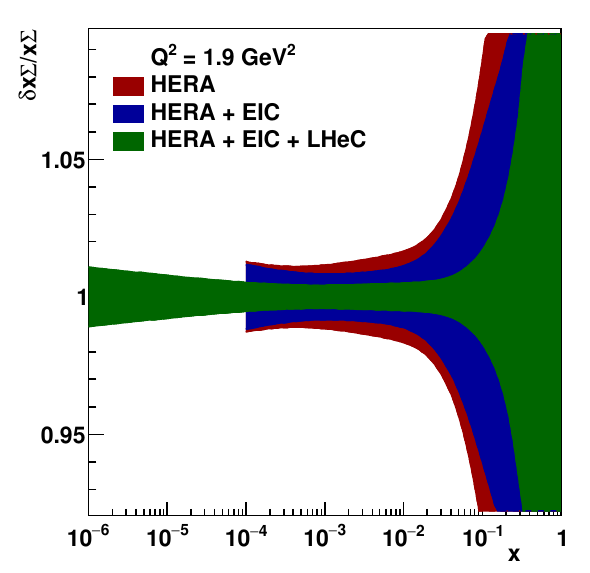}\\
\includegraphics[width=.29\textwidth]{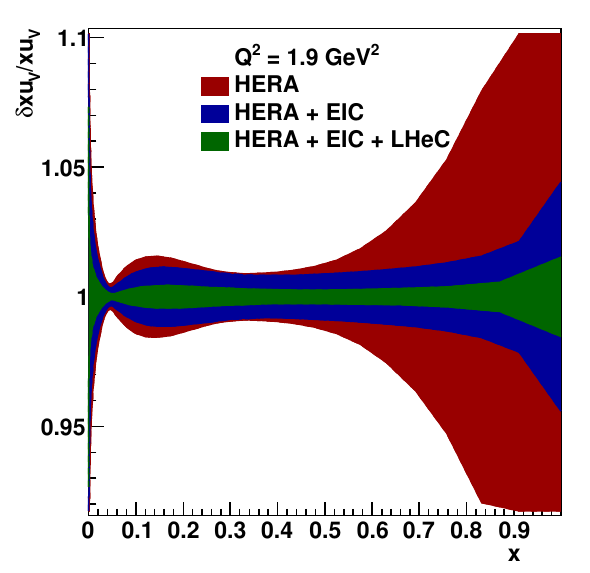}\hspace{0.4cm}
\includegraphics[width=.29\textwidth]{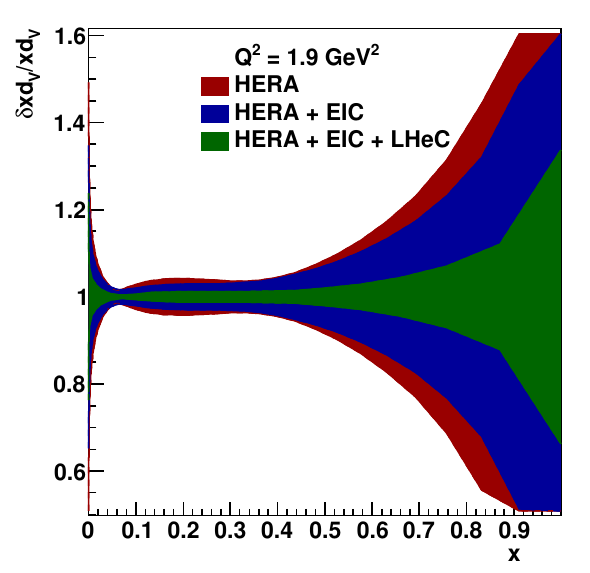}\\
\includegraphics[width=.29\textwidth]{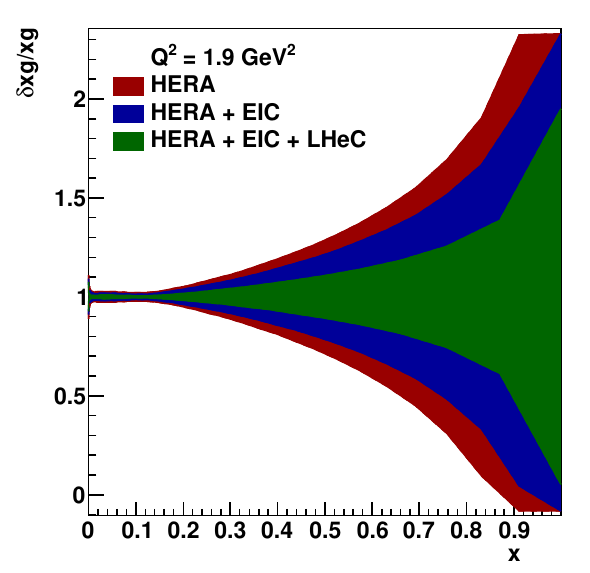}\hspace{0.4cm}
\includegraphics[width=.29\textwidth]{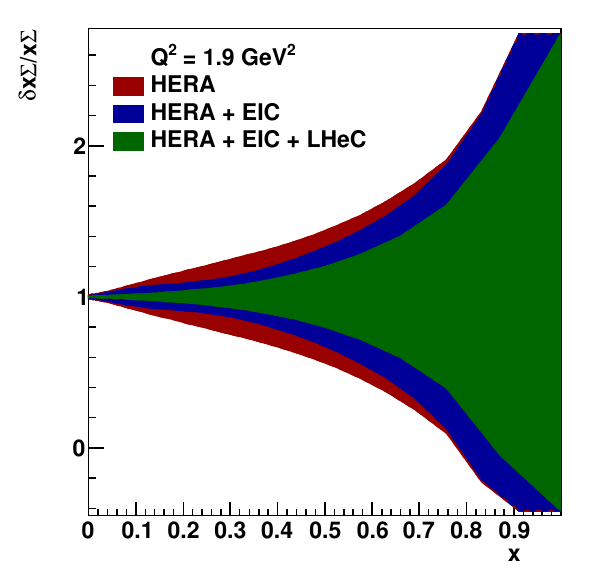}
\caption{Impact of simulated EIC and LHeC data on the NNLO collinear parton distributions of the proton shown on a logarithmic and linear
$x$ scale for $Q^2 = 1.9 \ {\mathrm {GeV^2}}$. 
The bands show relative experimental
uncertainties as a function of $x$ for the up-valence, 
down-valence, gluon and total sea distributions.}\vfill
\label{fig:CompLog01}
\end{center}
\end{figure}
Figure~\ref{fig:CompLog01} shows a comparison of the relative experimental uncertainties on the 
PDFs for fits to HERA data only,
HERA and EIC data, and HERA, EIC and LHeC data. 
They are presented as a function of $x$ for the up-valence, down-valence, gluon and total sea quark/antiquark distributions,
on both logarithmic and linear $x$ scales.
The parton distributions are drawn only in the $x$ range where experimental (pseudo-)data are expected to be available.
When adding the LHeC pseudo-data, there is a very substantial improvement 
of the uncertainties for all parton densities over the full $x$ range,
compared to the fits with HERA only and HERA + EIC pseudo-data. 
The biggest impact is seen in the low $x$ region, which is extended to $x \sim 10^{-6}$ for the fits with the LHeC.
The impact is visible for the moderate $x$ region as well.
A less pronounced improvement is also observed for the large $x$ region.

\subsection{Impact of individual data sets}

\begin{figure}[htb!]
\begin{center}
\includegraphics[width=.49\textwidth]{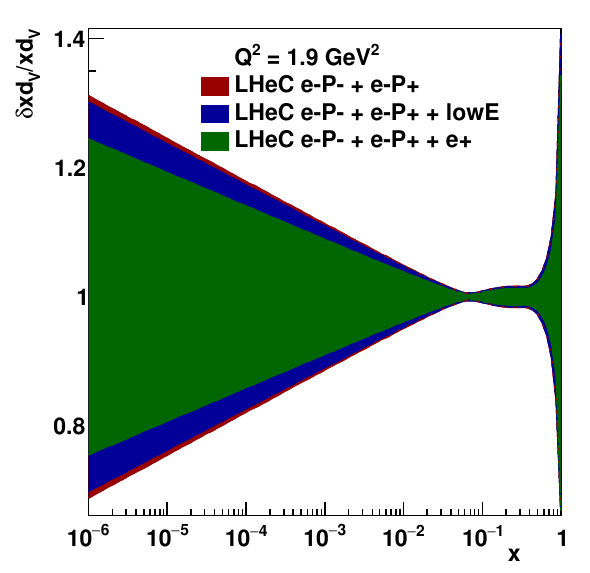}
\includegraphics[width=.49\textwidth]{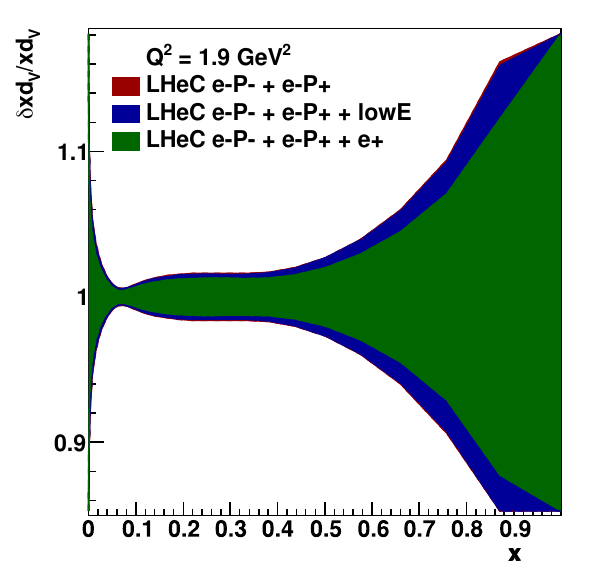}
\caption{Impact of sequentially adding simulated LHeC data samples on the NNLO collinear parton distribution of the down-valence quark in the HERA + EIC fits, shown on a logarithmic (left) and linear (right) $x$ scale for $Q^2 = 1.9 \ {\mathrm {GeV^2}}$. 
The bands show relative experimental
uncertainties as a function of $x$.}
\label{fig:LhecStack1}
\end{center}
\end{figure}

As outlined in Table~\ref{tab:lhecsamples}, the LHeC is intended to operate with several variations 
of the lepton beam.
The provisional run plan includes high energy runs at $\sqrt{s}=1296$~GeV, using electrons of both negative and positive polarisation ($P^-/P^+$), and unpolarised positrons. Additionally, lower energy runs with unpolarised electrons at $\sqrt{s}=490$~GeV are intended.
Here, we investigate separately the effect of runs with polarised electrons, unpolarised positrons, and unpolarised electrons at a reduced centre-of-mass energy, 
on the PDF uncertainties, with the baseline scenario provided by the HERA + EIC PDF fits. 
The statistics are dominated by the two polarised electron samples, with the combined samples totalling 1050~fb$^{-1}$ of integrated luminosity. Integrated luminosities of 1~fb$^{-1}$ each are projected for the positron and lower $\sqrt{s}$ electron samples.
We therefore consider first the fit of the HERA, EIC, and LHeC polarised data, then add the other LHeC samples sequentially.
The polarised electron samples alone are sufficient to constrain the uncertainties to nearly the final level achieved by the inclusion of all LHeC pseudo-data, except in the case of the down-valence distribution. Figure~\ref{fig:LhecStack1} shows the relative experimental uncertainties on the down-valence distributions, where the positron pseudo-data are found to further improve the uncertainty across the whole $x$ range, due to the positron CC data, which improve quark flavour separation.
The lesser impact of the low energy and positron data overall is a consequence of the much lower luminosity of these samples compared to the polarised electron data, as they make up only 0.1\% of the sample.
\subsection{Impact of reducing systematic uncertainties}
\label{ultimate}

\begin{figure}[htbp!]
\begin{center}
\includegraphics[width=.29\textwidth]{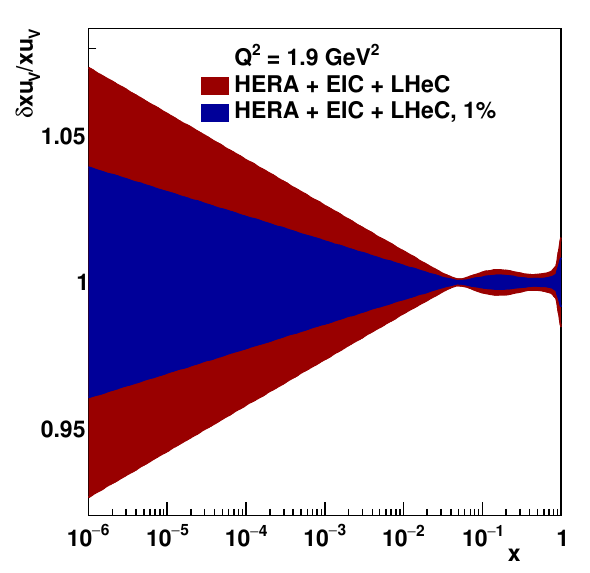}\hspace{0.4cm}
\includegraphics[width=.29\textwidth]{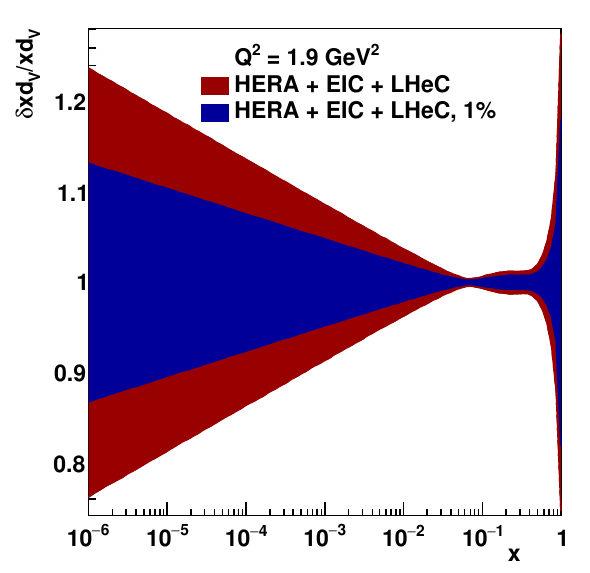}\\
\includegraphics[width=.29\textwidth]{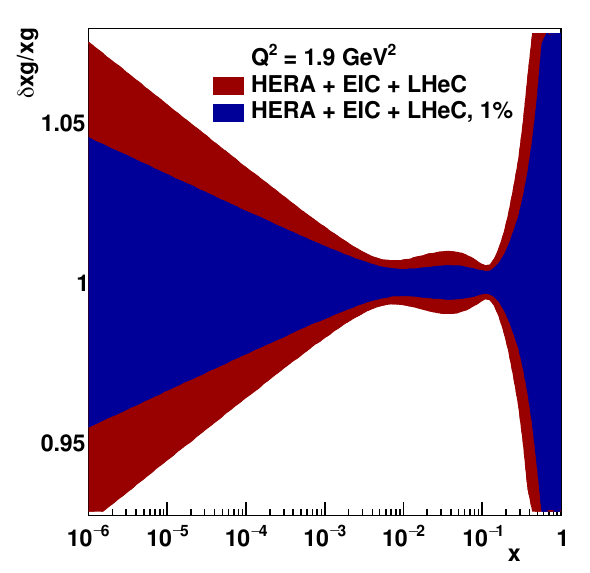}\hspace{0.4cm}
\includegraphics[width=.29\textwidth]{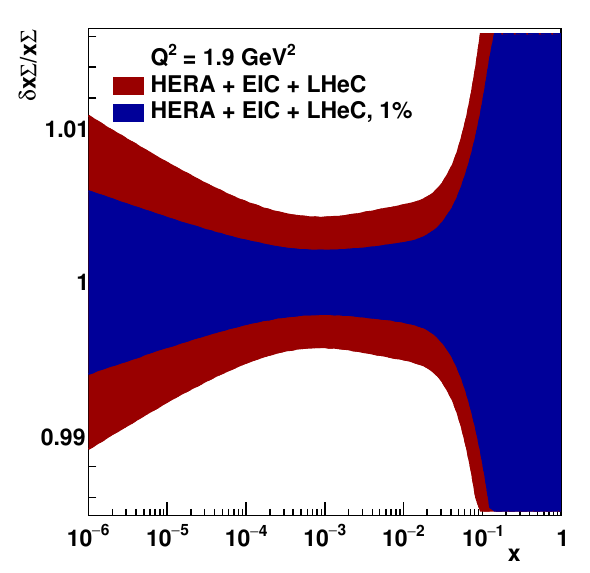}\\
\includegraphics[width=.29\textwidth]{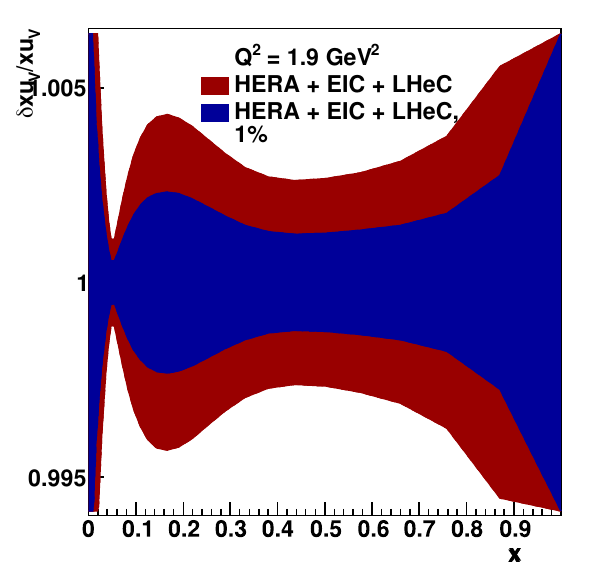}\hspace{0.4cm}
\includegraphics[width=.29\textwidth]{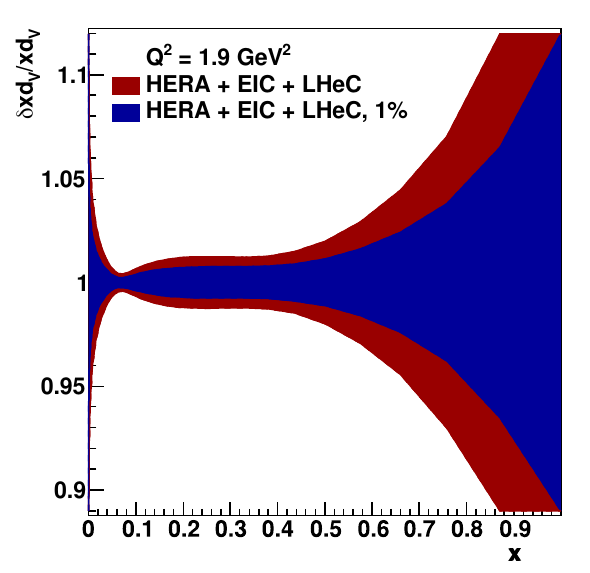}\\
\includegraphics[width=.29\textwidth]{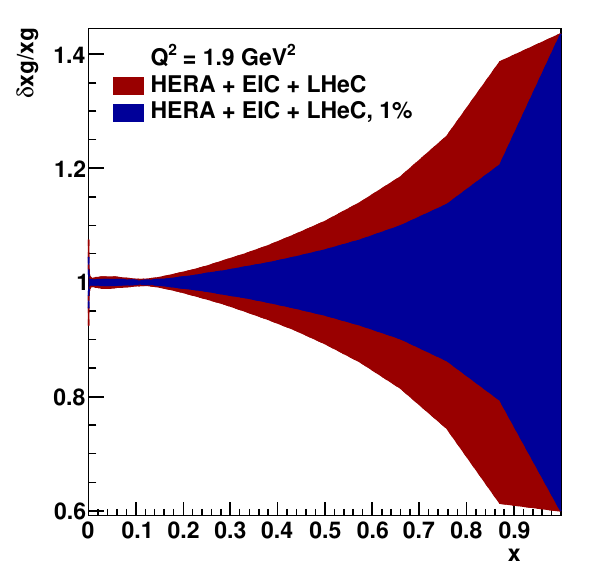}\hspace{0.4cm}
\includegraphics[width=.29\textwidth]{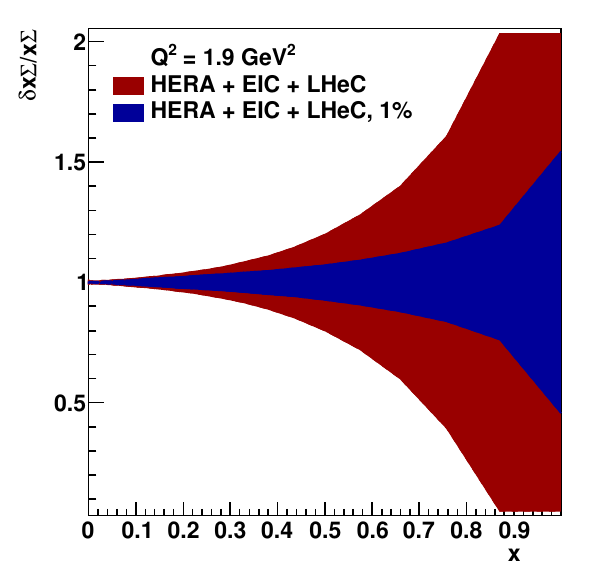}
\caption{Impact of the total data uncertainties on the NNLO collinear parton distributions of the proton from HERA + EIC + LHeC fits, shown on a logarithmic and linear $x$ scale for $Q^2 = 1.9 \ {\mathrm {GeV^2}}$. 
The bands show relative experimental
uncertainties as a function of $x$ for the up-valence, 
down-valence, gluon and total sea distributions.
The fits marked as ``$1\%$'' correspond to the more optimistic estimation of 
the total uncertainties of the simulated EIC and LHeC data described in the text. 
}
\label{fig:ultimate01}
\end{center}
\end{figure}

Next we explore a scenario in which the EIC and LHeC pseudo-data 
achieve a much more ambitious systematic uncertainty of $1\%$ on the cross sections, distributed equally between the correlated and uncorrelated uncertainties. 
For the LHeC polarised cross sections, an additional correlated polarisation uncertainty of $1\%$ is included in the analysis, as described in Section~\ref{errors-lhec-fcc}.
The results are shown in Figure~\ref{fig:ultimate01}. 
The precision of the PDFs for all partons demonstrates a clear, large improvement across the whole $x$ range
when the optimistic systematic uncertainty of 1\% is attributed to the pseudo-data.
The most realistic outcome may be expected to lie in between the two scenarios shown here.

\subsection{Ultimate picture: adding FCC-eh}

\begin{figure}[htbp!]
\begin{center}
\includegraphics[width=.29\textwidth]{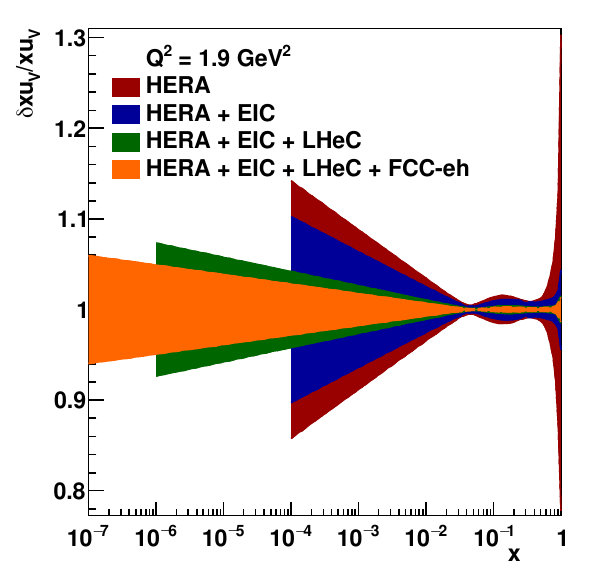}\hspace{0.4cm}
\includegraphics[width=.29\textwidth]{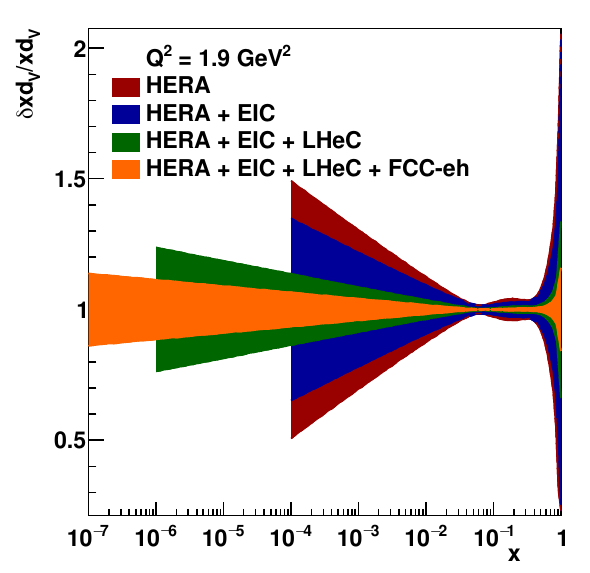}\\
\includegraphics[width=.29\textwidth]{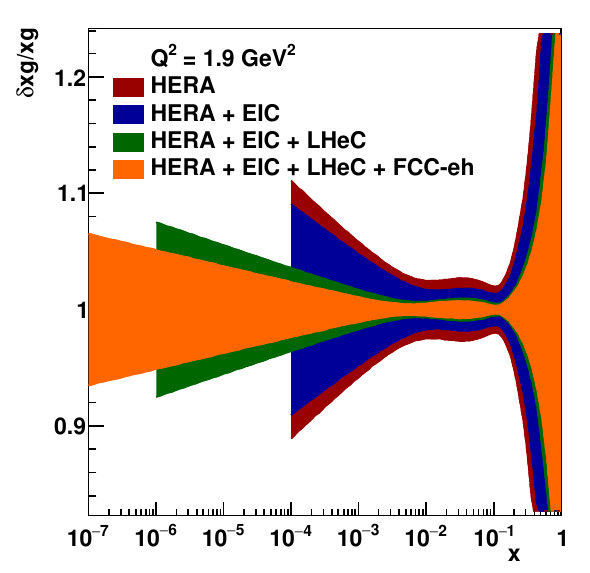}\hspace{0.4cm}
\includegraphics[width=.29\textwidth]{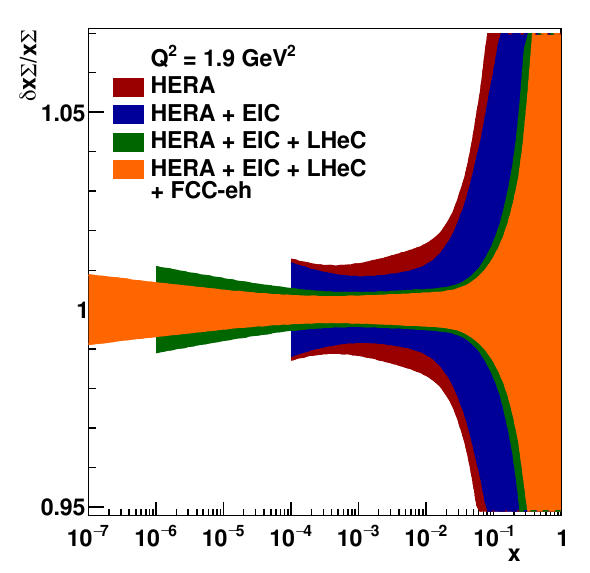}\\
\includegraphics[width=.29\textwidth]{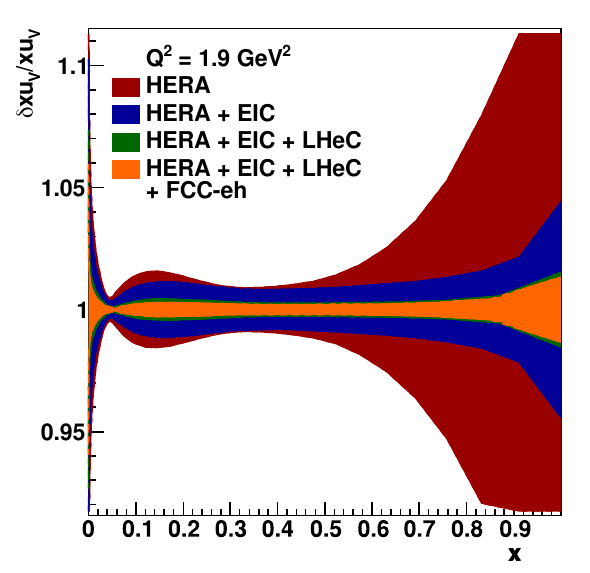}\hspace{0.4cm}
\includegraphics[width=.29\textwidth]{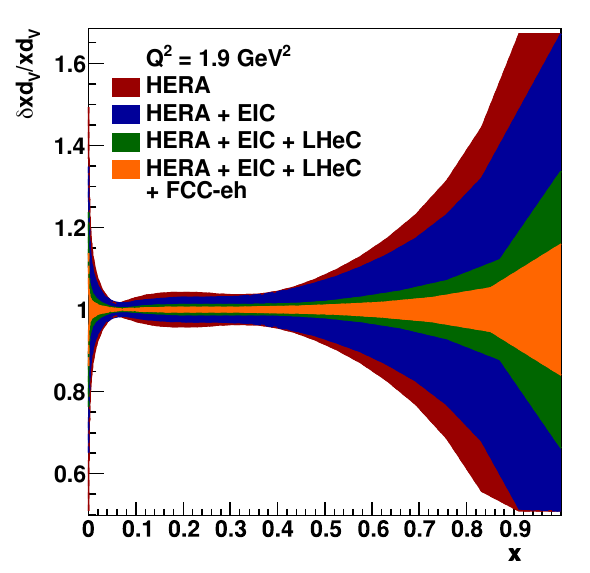}\\
\includegraphics[width=.29\textwidth]{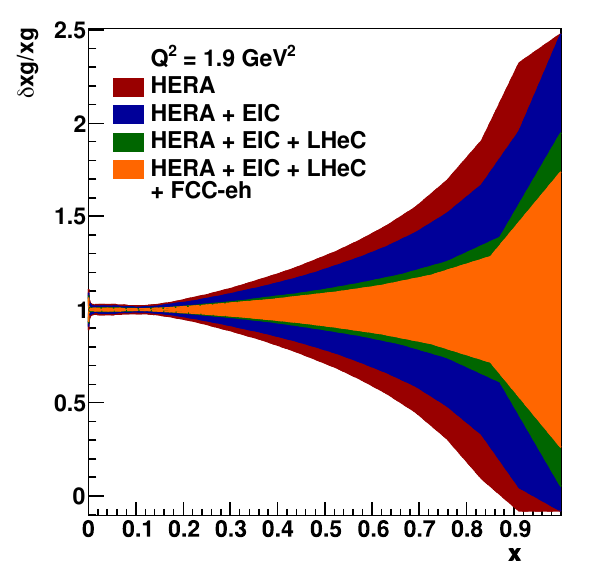}\hspace{0.4cm}
\includegraphics[width=.29\textwidth]{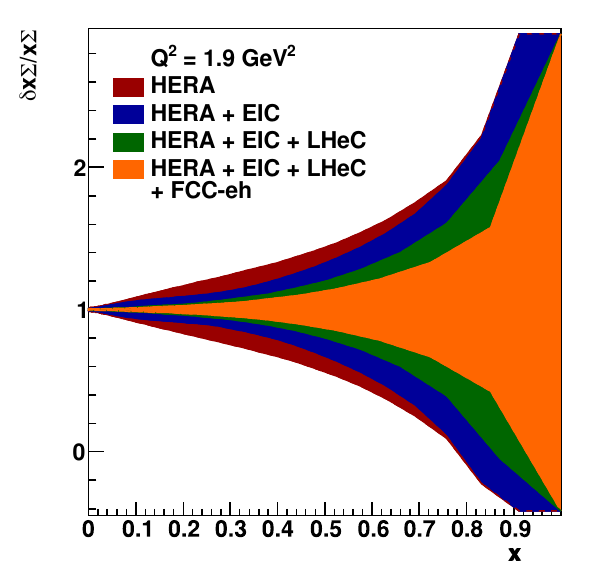}
\caption{Impact of simulated EIC, LHeC and FCC-eh data on the NNLO collinear parton distributions of the proton shown on a logarithmic 
and linear $x$ scale for $Q^2 = 1.9 \ {\mathrm {GeV^2}}$. 
The bands show relative experimental
uncertainties as a function of $x$ for the up-valence, 
down-valence, gluon and total sea distributions.}
\label{fig:CompLog1}
\end{center}
\end{figure}

Next we consider a scenario for the more distant future,
when the FCC facility may exist and operate in electron-hadron mode, delivering inclusive DIS measurements over a wide phase-space, as shown in Figure~\ref{phasespace}. 
Alongside the HERA, EIC, and LHeC (pseudo-)data with uncertainties as originally described in Sections~\ref{errors-eic} and \ref{errors-lhec-fcc}, we include the FCC-eh pseudo-data, also described in Section~\ref{errors-lhec-fcc}, and repeat the fitting procedure.
Figure~\ref{fig:CompLog1} shows a comparison of relative experimental uncertainties on the 
PDFs for fits to HERA data only,
HERA and EIC data, HERA, EIC and LHeC data (as shown before in Figure~\ref{fig:CompLog01}),  and finally HERA and all future collider data: EIC, LHeC, and FCC-eh. 
They are presented as a function of $x$ for the up-valence, down-valence, gluon and total sea distributions,
on a logarithmic and linear $x$ scale.
The inclusion of the FCC-eh pseudo-data leads to a clear improvement of the uncertainties for the PDFs of all parton species. However, the improvement is not as strong as the improvement from the addition of EIC and LHeC pseudo-data.
The largest impact is found, unsurprisingly, in the low $x$ region, where the data now extend to $x \sim 10^{-7}$. 
In the kinematic region where LHeC pseudo-data are present, the addition of FCC-eh pseudo-data to the fits improves the PDF determination only marginally, with the exception 
of the down-valence quark where FCC-eh pseudo-data reduce the uncertainties more noticeably.
For the large-$x$ region, the improvements coming from the FCC-eh data are smaller, but can be seen in the case of the down-valence quark and the total sea, as well as a slight improvement for the gluon.

\begin{figure}[htbp!]
\begin{center}
\includegraphics[width=.29\textwidth]{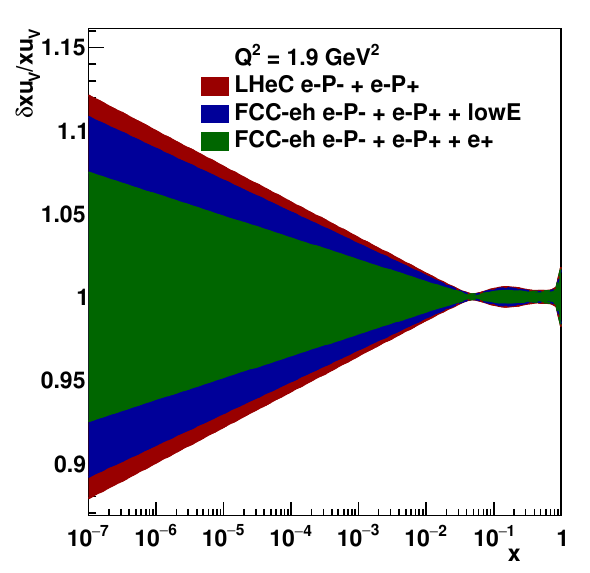}\hspace{0.4cm}
\includegraphics[width=.29\textwidth]{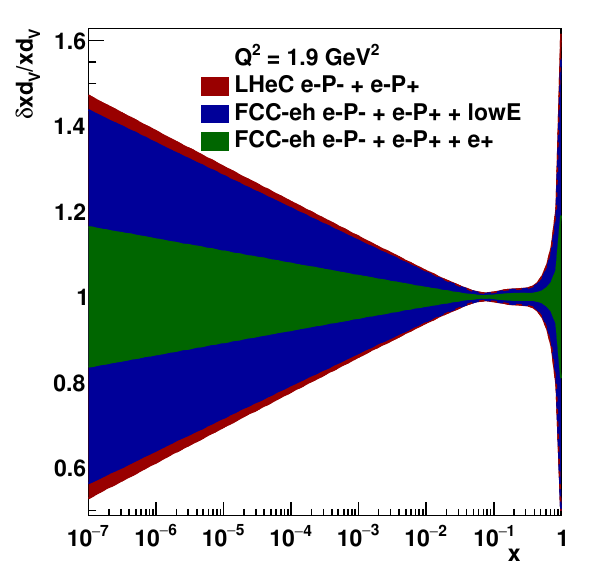}\\
\includegraphics[width=.29\textwidth]{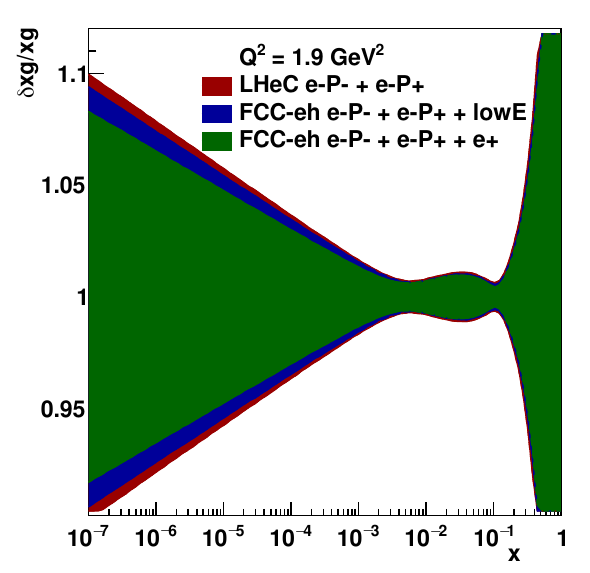}\hspace{0.4cm}
\includegraphics[width=.29\textwidth]{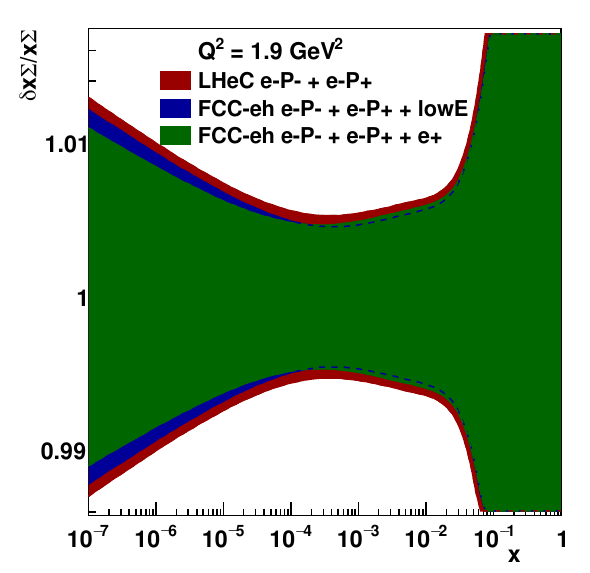}\\
\includegraphics[width=.29\textwidth]{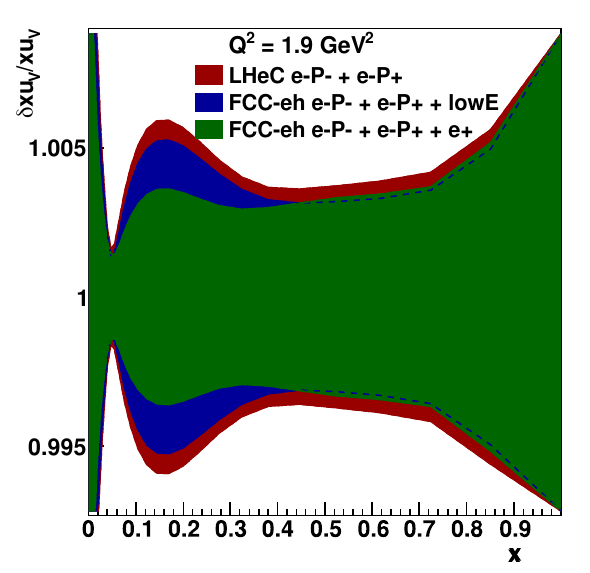}\hspace{0.4cm}
\includegraphics[width=.29\textwidth]{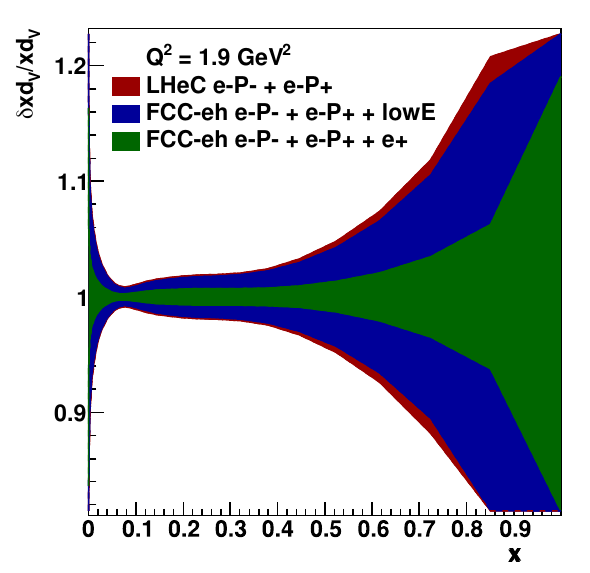}\\
\includegraphics[width=.29\textwidth]{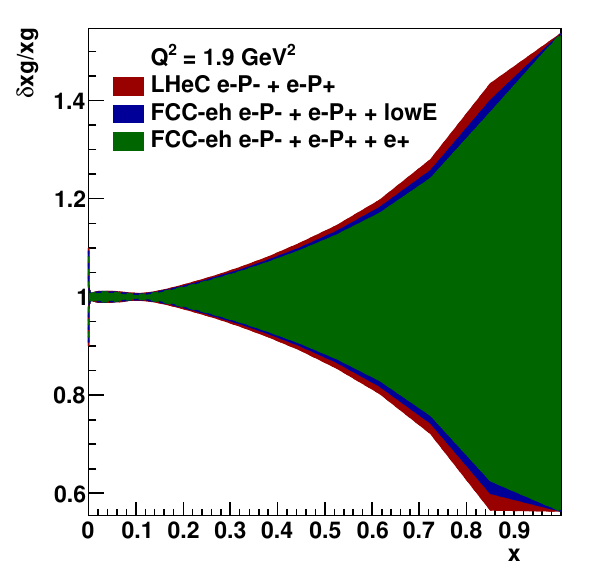}\hspace{0.4cm}
\includegraphics[width=.29\textwidth]{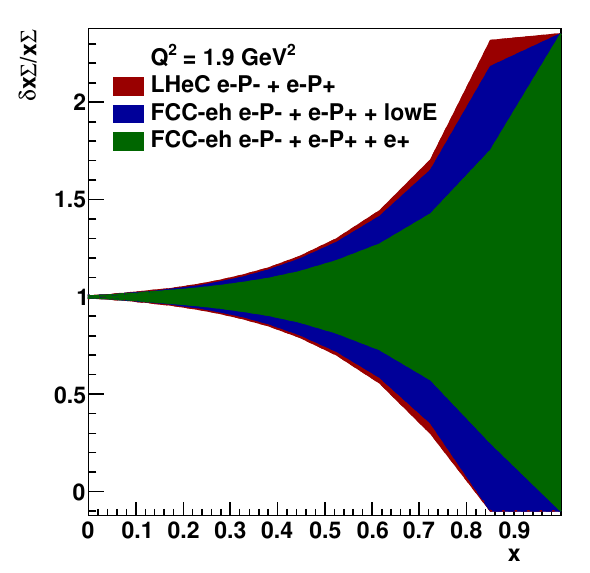}
\caption{Impact of the separate simulated FCC-eh samples on the NNLO collinear parton distributions of the proton from HERA + EIC + LHeC fits, shown on a logarithmic and linear $x$ scale for $Q^2 = 1.9 \ {\mathrm {GeV^2}}$. 
The bands show relative experimental
uncertainties as a function of $x$ for the up-valence, 
down-valence, gluon and total sea distributions.
}
\label{fig:ultimate1}
\end{center}
\end{figure}

As for the LHeC, the plans for operating FCC-eh include a few possible variations 
of the lepton beam: a high energy electron beam configuration with both negative and positive 
polarisation, a positron beam at the same energies with no polarisation, and an unpolarised electron beam at a lower centre-of-mass energy, see Table~\ref{tab:fccsamples}.
Similarly to the LHeC, the polarised electron samples are the largest ones.
In comparison to the LHeC additional samples, the additional samples are attributed higher luminosities, with the positron and low energy samples each making up $\sim10$\%.
For the LHeC, these samples make up only $\sim0.1$\% (see Table~\ref{tab:lhecsamples}) of the total luminosity, and therefore do not result in such a large impact on the PDFs.
If we once again look separately at the effect of
electron, positron and low energy data from FCC-eh on the PDF uncertainties, the positron samples and the lower $\sqrt{s}$ electron samples have a larger impact on the PDFs sensitivity, due to the larger projected luminosity.
This is illustrated in Figure~\ref{fig:ultimate1}, which shows the precisions on the different parton distributions for various samples.
The strongest influence on the precision comes from the positron sample,
especially for the down-valence quark, which shows a clear improvement over the whole $x$ range. The precision on the up-valence distribution is also greatly improved by the $e^+$ data in the intermediate $x$ range. The effect is smaller for the gluon and the total sea distributions, though an improvement with the inclusion of the $e^+$ data is apparent for the sea distribution at large $x$.
A smaller improvement is observed with the inclusion of the low energy sample compared to the positron case.
The large impact of the positron sample in the FCC-eh case may motivate a decision to collect more positron data at the LHeC.

The systematic uncertainties foreseen for future FCC-eh DIS measurements are already very small, with the projected uncertainties for much of the phase-space already approaching $1 \%$. 
No significant improvement was found when applying the optimistic uncertainty assumptions introduced in Section~\ref{ultimate} to the FCC-eh samples.

\subsection{Strong coupling}

\begin{figure}[htb!]
\begin{center}
\includegraphics[width=.75\textwidth]{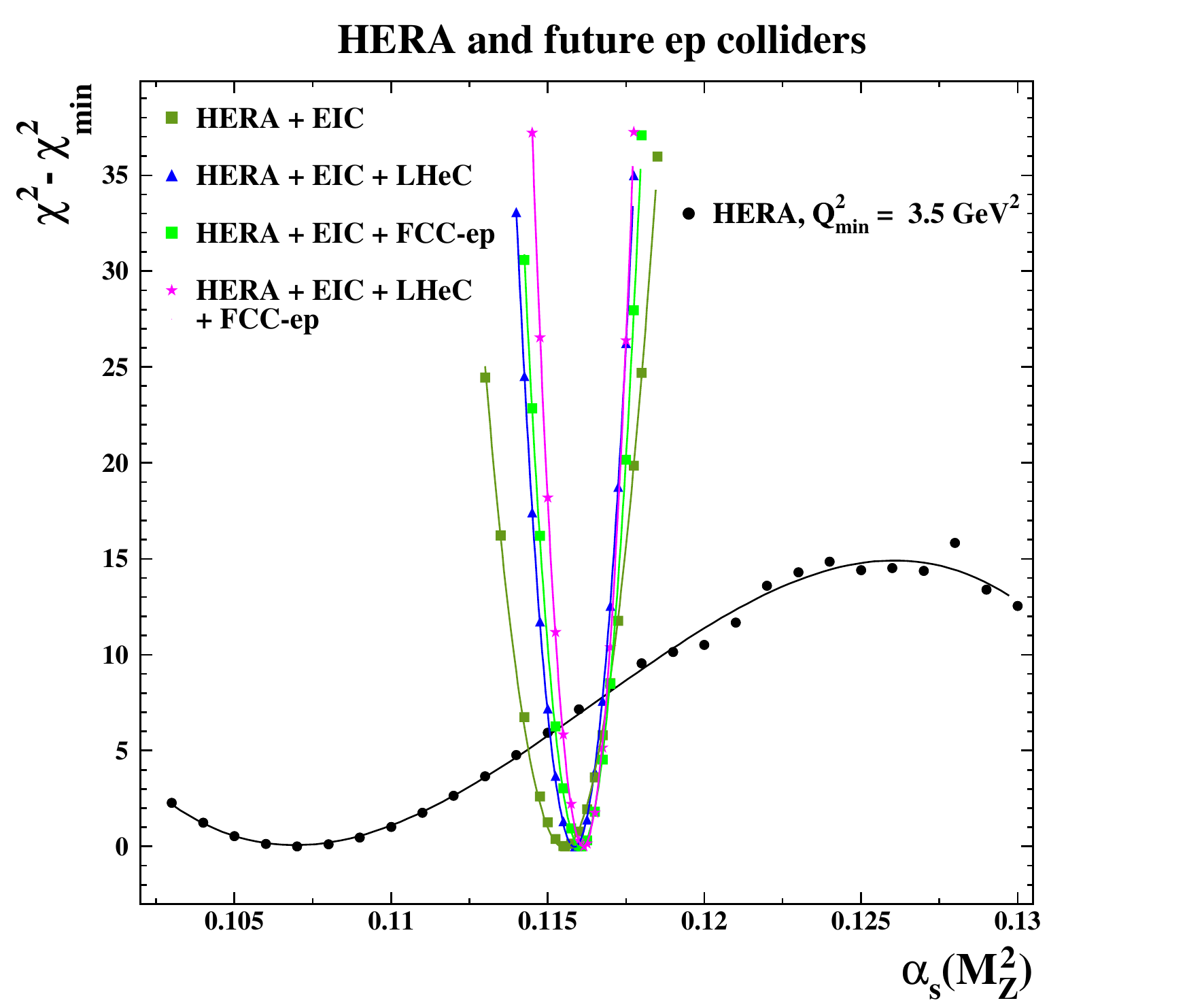}
\caption{$\Delta\chi^2 = \chi^2 - \chi^2_{min}$ vs. $\alpha_s(M^2_{Z})$ for 
the NNLO fits to HERA data on inclusive $ep$ scattering only, 
and also with the addition of simulated inclusive data from EIC, LHeC and FCC-eh. 
The HERA points are taken from~\cite{H1:2015ubc}.
}
\label{fig:as}
\end{center}
\end{figure}

Previous publications~\cite{Cerci:2023uhu} have shown that the full EIC inclusive DIS data will have 
a substantial impact on 
the precision of the strong coupling, $\alpha_s$, extracted in fits to DIS data only. 
Following these studies, a similar analysis is performed here to project the precision with which the strong coupling may be extracted from fits to inclusive HERA, EIC, LHeC and FCC-eh data. 
Taking $\alpha_s$ as a free parameter, a simultaneous QCD fit of the PDFs and $\alpha_s$ is performed in the HERAPDF2.0 
framework~\cite{H1:2015ubc} described in Section~\ref{herapdf}.
The same fits are repeated for the HERA data with the addition of various combinations of pseudo-data from the three future colliders. 
The experimental uncertainties on the values obtained using the additional EIC, LHeC and FCC-eh data can be directly compared.
The model and parametrisation uncertainties are expected to be very small, so are not considered here. For inclusive DIS data, there is currently no consensus on the method used in the estimation of uncertainties due missing higher orders in the framework of QCD (as discussed in~\cite{Cerci:2023uhu} and~\cite{Harland-Lang:2025eei}). Such uncertainties are expected to be comparable to the experimental uncertainties for the treatment at NNLO adopted here, but the situation is expected to improve as the state-of-the-art moves towards N$^3$LO, and as theoretical advancements occur on the timescale of the future experiments considered here.
The results of the projected $\alpha_s(M^2_Z)$ extractions are summarised in Table~\ref{tab:alphas}, and the $\chi^2$ scans as a function of $\alpha_s(M_Z^2)$ shown in Figure~\ref{fig:as}, with and without the inclusion of the future $ep$ collider pseudo-data.
Each point in the figure corresponds to a full QCD fit, with all PDF parameters free and a fixed
 value of the strong coupling.
The points corresponding to the HERA-only result are taken from~\cite{H1:2015ubc}. 

The extracted values of $\alpha_s(M^2_{Z})$ are, as expected, very close to each other and to the input value of 0.116 used in the generation of the pseudo-data. 
The experimental uncertainties on these determinations are very competitive compared to 
present measurements ($\sim 0.8$\% uncertainty on the world average~\cite{PhysRevD.110.030001}) and Lattice calculation (0.6\% uncertainty~\cite{FlavourLatticeAveragingGroupFLAG:2024oxs}).
The HERA + EIC scenario in this study yields a experimental uncertainty of approximately $0.4\%$, suggesting that a world leading measurement may be possible with EIC data as the only additional ingredient, even after accounting for the impact of higher-order corrections on the total uncertainty.
The other future colliders do, however, significantly improve the precision beyond that of the HERA + EIC only determination.
The inclusion of the LHeC brings the precision to $\sim0.3$\%, and if pseudo-data from all three future colliders are used together in the fit, the precision is half of that achieved for HERA + EIC measurement, at the level of 0.2\%.
\begin{table}[htb!]
\centerline{
\begin{tabular}{|l|c|}
\hline
DIS data/pseudo-data & Experimental uncertainty \\ \hline 
HERA + EIC  & $\pm 0.00049$  (0.42\%)\\
HERA + EIC + LHeC  & $\pm 0.00032$ (0.27\%)\\
HERA + EIC + FCC-eh & $\pm 0.00032$ (0.28\%)\\
HERA + EIC + LHeC + FCC-eh& $\pm 0.00027$ (0.23\%)\\ \hline
\end{tabular}}
\vskip 0.4cm
\caption{Values and experimental uncertainties on the strong coupling $\alpha_s(M^2_Z)$ for fits performed using different combinations of DIS samples.
}
\label{tab:alphas}
\end{table}

\section{Summary and conclusions}
\label{concl}

In this study we investigate how our knowledge of parton distribution functions and the strong coupling may evolve in the future when including data from multiple proposed future colliders. The baseline scenario is derived from previous work in which simulated Electron-Ion Collider (EIC) data were added to the existing HERA data. Here, we additionally study the impact of simulated data from the proposed Large Hadron electron Collider (LHeC), and the Future Circular Collider in eh mode (FCC-eh).

It is clear that both the LHeC and FCC-eh facilities provide the opportunity to significantly improve our understanding of collinear PDFs, particularly in the small‑$x$ regime. These machines will not only provide high precision DIS data, but will also significantly extend the kinematic phase space of DIS measurements used in such PDF extractions. To complement the existing HERA data set, the EIC will deliver high‑precision measurements at large $x$, and also extends down to $x \sim 10^{-4}$, thereby improving global PDF extractions from DIS at both large and small values of $x$. The LHeC is expected to extend this reach to $x \sim 10^{-6}$, while the FCC‑eh could potentially probe values as low as $x \sim 10^{-7}$. In DIS‑only PDF fits incorporating HERA, EIC, and LHeC (pseudo‑)data, a substantial reduction in PDF uncertainties is observed across the full $x$ range when compared to fits based solely on HERA measurements. 

Under optimistic assumptions for the achievable systematic uncertainties at the EIC and LHeC, we find that further significant improvements in PDF precision are possible, highlighting the critical importance of controlling systematic effects at these future facilities. While the FCC‑eh represents a longer‑term prospect, our studies indicate that even after the full exploitation of EIC and LHeC data, FCC‑eh measurements will still provide powerful additional constraints on collinear PDFs at very low $x$, surpassing the level of precision attainable after the completion of data taking at the LHeC.

With data from HERA and future colliders it also becomes possible to extract the strong coupling $\alpha_s$ as a free parameter in a simultaneous fit of PDFs and $\alpha_s$. Previous studies have demonstrated that DIS data from the EIC can provide a substantially improved precision on $\alpha_s$ by performing a joint HERA+EIC extraction, which achieves an experimental precision comparable to the current world average of global experimental data, and to Lattice QCD calculations. The subsequent inclusion of measurements from the proposed LHeC and FCC-eh facilities is expected to further decrease the associated uncertainties, potentially by nearly a factor of two relative to the combined HERA+EIC determination.

\section*{Acknowledgements}

We would like to thank Max Klein and Claire Gwenlan for many fruitful physics discussions.
We would like to thank Javier Jim\'enez-L\'opez for his help with generating the pseudo-data.

\bibliography{bib}

\end{document}